\documentclass[11pt,a4paper]{article}
\usepackage[T1]{fontenc}
\usepackage{lmodern}
\usepackage{amsmath,amssymb,amsfonts}
\usepackage{bm}
\usepackage{graphicx}
\usepackage{booktabs}
\usepackage[margin=2.5cm]{geometry}
\usepackage[superscript,biblabel]{cite}
\usepackage[hidelinks]{hyperref}
\newcommand{\refcite}[1]{\citen{#1}}

\begin{document}

\title{Dirac pair production by a smoothly rounded exponential electric pulse}

\author{V\'ictor M. Villalba\\[4pt]
\small School of Mathematics, Monash University,\\
\small Clayton, Victoria 3800, Australia\\
\small \texttt{victor.villalba2@monash.edu}}

\date{}

\maketitle

\begin{abstract}
We study Dirac pair production by a smooth regularisation of the symmetric
exponential peak field, $E_{\rm c}(t)=E_0e^{-|t|/a}$.  The cusp problem is
treated first: its exact Whittaker-function solution provides the analytic
in/out spectrum against which the fermionic quantum-kinetic calculation is
benchmarked to a relative accuracy better than $2\times10^{-9}$.  We then replace the
cusp by the smooth family
$E_\tau(t)=E_0\exp[-(\sqrt{t^2+\tau^2}-\tau)/a]$ and compare fixed-peak,
fixed-impulse and fixed peak-and-impulse normalisations.  The cusp leaves a
clear ultraviolet signature: its out spectrum has an algebraic tail, whereas
rounding introduces exponential suppression.  Near the spectral maximum and
in the integrated yield, the effect of rounding depends strongly on what is
held fixed.  Finite-time momentum spectra, plotted in the same representation
as for the exact cusp, retain their transient multi-peak structure after
rounding; these features are therefore not specific to the non-analytic
point.
\end{abstract}



\section{Introduction}\label{sec:introduction}

Vacuum pair creation in an external electric field is one of the clearest
non-perturbative predictions of quantum electrodynamics.  For a constant,
spatially uniform field, the imaginary part of the one-loop effective
Lagrangian gives the familiar exponentially suppressed Schwinger rate\cite{HeisenbergEuler,Schwinger}.  Time-dependent backgrounds introduce an
additional dependence on pulse duration and shape, and this dependence is
central to the dynamical and dynamically assisted Schwinger mechanisms\cite{Schutzhold2008,DunneGiesSchutzhold2009,Fedotov2023}.
The sensitivity of the yield to the shape of a time-dependent pulse was
established by the exactly solvable treatment of Nikishov\cite{Nikishov1969},
the alternating-field analysis of Brezin and
Itzykson\cite{BrezinItzykson1970}, and the quasiclassical imaginary-time
method of Popov\cite{Popov1971}%
, and has since been studied in detail for dynamically assisted pulses\cite{Linder2015}.

Exactly solvable profiles provide analytic benchmarks for semiclassical,
worldline-instanton and numerical methods\cite{Fedotov2023,DunneSchubert2005,DumluDunne2011}.  Two such profiles with
exponentially decaying tails are the Sauter
pulse\cite{Sauter1931} $E_0\,\mathrm{sech}^2(t/T)$
and the exponential peak field.  In its symmetric form the latter is
\begin{equation}
 E_{\rm c}(t)=E_0e^{-|t|/a}.
 \label{eq:cusp}
\end{equation}
Both pulses decay exponentially at large $|t|$, but their analytic structure
is very different.  The Sauter pulse is smooth on the real axis, and its
nearest complex singularities are poles at $t=\pm i\pi T/2$.  The field
\eqref{eq:cusp} is continuous but has a cusp at $t=0$, where $\dot E$ jumps
from $E_0/a$ to $-E_0/a$.  Adorno, Gavrilov and Gitman solved the Dirac and
Klein--Gordon problems exactly for the general, possibly asymmetric, peak field
$E_p e^{k_1t}\,(t<0)$, $E_pe^{-k_2t}\,(t>0)$; see
Ref.~\refcite{AdornoGavrilovGitman2016}.
Equation~\eqref{eq:cusp} is the symmetric case $k_1=k_2=1/a$, $E_p=E_0$.
Its in/out spectrum is therefore known in closed form.  The same group has
since catalogued further exactly solvable $t$-electric potential
steps\cite{AdornoGavrilovGitman2017,AdornoGavrilovGitman2018} and treated the corresponding
space-dependent exponential steps\cite{GavrilovGitmanShishmarev2017}.

Such a cusp is an idealisation.  It is natural to ask which features of the
pair spectrum are controlled by the non-analytic point, and which are
properties of the exponential pulse as a whole.  The question also matters for
semiclassical methods.  Worldline-instanton and Stokes-line treatments rely on
the analytic continuation of the background into the complex time plane\cite{DunneSchubert2005,DumluDunne2011,DumluDunne2010,AkkermansDunne2012}.  A piecewise field
admits no single continuation through $t=0$, so these methods require either a
carefully defined piecewise continuation or an analytic regularisation of the
cusp.

In this work we introduce such a regularisation: a one-parameter family of
smooth pulses that keeps the peak field and the exponential decay rate of
Eq.~\eqref{eq:cusp}, replaces the cusp by a rounded cap of adjustable width
$\tau$, and converges to Eq.~\eqref{eq:cusp} as $\tau\to0$.  For $\tau>0$ the
field is real-analytic on the whole real axis, and its nearest complex
singularities are branch points at $t=\pm i\tau$, which approach the real axis
as the cusp is restored.  The corresponding vector potential is not an
elementary function.  We therefore use the fermionic quantum-kinetic
equations\cite{Schmidt1998,Kluger1991,Hebenstreit2010,Fedotov2011}, and
benchmark them against the exact peak-field solution at $\tau=0$.

Pulse-shape comparisons have no normalisation-free answer.  Rounding at fixed
peak raises the field at \emph{every} instant, because
$\sqrt{t^2+\tau^2}-\tau\leq|t|$, so both the impulse (the integrated field, which sets the kinetic-momentum shift of a charge)
and the potential step seen by each mode grow with $\tau$; at $\tau/a=1$ the
impulse is larger by $64\%$.  Holding the impulse fixed instead lowers the peak
field, by $39\%$ at the same width.  Neither comparison is a statement about
shape alone.  We therefore study three families.  Fixed peak and fixed impulse
correspond to the two natural experimental constraints---a ceiling on the
attainable field strength, and a fixed total impulse $\mathcal I=\int E\,dt$ (the integrated field), equivalently a fixed kinetic-momentum shift $e\mathcal I$ for a charge $e$ between the in and out regions (the canonical momentum is conserved)---while the
third, fixed peak \emph{and} impulse, shortens the exponential tails as the
centre is rounded and is the only family in which shape is the sole variable.
The three are not interchangeable: over the parameters scanned they disagree on
whether rounding enhances or suppresses the yield, at every rounding width
considered.

We base our physical conclusions on asymptotic observables: the out spectrum
and its momentum integral.  The instantaneous particle number evaluated while
the field is on is not an observable of the full pulse.  Its value at time
$t_*$ equals the out spectrum of a different background, one that follows the
original field up to $t_*$ and is then switched off instantaneously\cite{Ilderton2022}.  Such a sudden switch-off can itself change the yield
substantially\cite{AleksandrovSevostyanovShabaev2025}.  We show the
time-resolved number only to illustrate this point.

Our main results are as follows.  By the ultraviolet tail we mean the
large-energy, large-momentum part of the asymptotic spectrum.  This region is
especially sensitive to rapid temporal variation and to non-analytic features
of the background.  The ultraviolet tail is the clearest signature of the
cusp.  For the cusp itself the occupation falls
off as a power, $N^{\rm out}_{\mathbf p}\simeq
(eE_0\epsilon_\perp)^2/(16a^2\omega_0^8)$, set by the jump in $\dot E$.  For
$\tau>0$ it acquires an additional factor $e^{-4\tau\omega_0}$ controlled by
the branch points at $\pm i\tau$.  Near the spectral maximum, by contrast, the
effect of rounding is dominated by the normalisation convention.  At fixed peak
and impulse and for $ma=eE_0/m^2=1$, rounding increases the integrated pair
density by up to about $28\%$ and approaches the Sauter pulse with the same
peak and impulse.  For strong rounding ($\tau/a=1$) the sign of this shape effect depends on the field strength.
At fixed peak and impulse, mild rounding enhances production in every regime studied, whereas at fixed impulse rounding always suppresses it and at fixed peak the sign depends on the regime.  In the
perturbative weak-field limit, however, strongly rounded pulses and the Sauter
pulse produce fewer pairs than the cusp, because the high-frequency content of
the cusp then controls the yield.  The
transient overshoot of the instantaneous particle number is present for every
member of the family and for the Sauter pulse, so it is not a signature of the
cusp.

The article is organised as follows.  Section~\ref{sec:exact} gives the exact
Whittaker-function solution for the symmetric cusp and the corresponding
in/out spectrum used as the analytic benchmark.  Section~\ref{sec:field}
introduces the rounded field, its analytic structure and the three
normalisations.  Section~\ref{sec:kinetic} derives the quantum-kinetic system,
explains the finite-time particle number and gives the numerical benchmark.
Section~\ref{sec:results} presents finite-time momentum spectra, asymptotic
spectra, ultraviolet tails and momentum-integrated densities.
Sections~\ref{sec:discussion} and \ref{sec:conclusion} discuss the results and
summarise the conclusions.

\section{Exact symmetric cusp benchmark}\label{sec:exact}

Before introducing the rounded family, we record the exact solution for the
symmetric exponential peak field.  This calculation is not presented as a new
solvable background: it is the symmetric case of the general peak field of
Ref.~\cite{AdornoGavrilovGitman2016}.  Its role here is twofold.  First, it
fixes the conventions for canonical and kinetic momentum.  Second, it provides
an analytic in/out spectrum against which the quantum-kinetic calculation can
be tested without numerical ambiguity.

For
\begin{equation}
 E_{\rm c}(t)=E_0e^{-|t|/a}
\end{equation}
we choose the gauge
\begin{equation}
 A_{\rm c}(t)=
 \begin{cases}
 V_0e^{-t/a},&t>0,\\
 V_0(2-e^{t/a}),&t<0,
 \end{cases}
 \qquad V_0=aE_0,
 \label{eq:exactpotential}
\end{equation}
so that $E_{\rm c}=-\dot A_{\rm c}$,
$A_{\rm c}(+\infty)=0$, $A_{\rm c}(-\infty)=2V_0$, and
$A_{\rm c}(0)=V_0$.  Thus the total potential step is $2V_0$.

After Fourier transforming in space, the canonical momentum
$\mathbf p=(\mathbf p_\perp,p_z)$ is conserved.  The field enters through the
kinetic longitudinal momentum
\begin{equation}
 P_{\rm c}(t)=p_z-eA_{\rm c}(t),
\end{equation}
while the transverse momentum combines with the mass into
\begin{equation}
 \epsilon_\perp=\sqrt{m^2+p_\perp^2}.
\end{equation}
For each spin projection the four-component Dirac equation reduces to the
two-level system
\begin{equation}
 i\frac{d}{dt}\begin{pmatrix}\phi_1\\ \phi_2\end{pmatrix}
 =\begin{pmatrix}
   -P_{\rm c}(t)& i\epsilon_\perp\\
   -i\epsilon_\perp& P_{\rm c}(t)
  \end{pmatrix}
 \begin{pmatrix}\phi_1\\ \phi_2\end{pmatrix}.
 \label{eq:twocomp}
\end{equation}
The instantaneous eigenvalues of this matrix are
\begin{equation}
 \pm\omega_{\rm c}(t),\qquad
 \omega_{\rm c}(t)=\sqrt{\epsilon_\perp^2+P_{\rm c}^2(t)}.
\end{equation}
Hence the time-dependent field mixes an instantaneous positive-energy and
negative-energy state separated by the gap $2\omega_{\rm c}$.

It is useful to eliminate one spinor component.  Differentiating the equation
for $\phi_2$, using the equation for $\phi_1$, and noting that
$\dot P_{\rm c}=eE_{\rm c}$ gives
\begin{equation}
 \ddot\phi_2+
 \left[\omega_{\rm c}^2(t)+ieE_{\rm c}(t)\right]\phi_2=0.
 \label{eq:exactsecondorder}
\end{equation}
The term $ieE_{\rm c}$ is characteristic of the Dirac spinor equation and distinguishes it from the
corresponding scalar equation.

On either side of $t=0$ the field is a single exponential.  Introduce
\begin{equation}
 z=2iaeV_0e^{-|t|/a}.
\end{equation}
For $t>0$, $dz/dt=-z/a$, whereas for $t<0$, $dz/dt=z/a$.  With
$\phi_2=z^{-1/2}W(z)$, Eq.~\eqref{eq:exactsecondorder} becomes the standard
Whittaker equation\cite{DLMF}
\begin{equation}
 \frac{d^2W}{dz^2}
 +\left[-\frac14+\frac{\kappa}{z}
 +\frac{\frac14-\mu^2}{z^2}\right]W=0,
 \label{eq:whittakereq}
\end{equation}
with different parameters on the two sides:
\begin{align}
 t>0:&\quad \kappa=ip_za+\tfrac12,\qquad
 \mu=ia\omega_+,\nonumber\\
 t<0:&\quad \bar\kappa=-i\bar p_za+\tfrac12,\qquad
 \bar\mu=ia\omega_-,
 \label{eq:whittakerparams}
\end{align}
where
\begin{equation}
 \bar p_z=p_z-2eV_0,\qquad
 \omega_+=\sqrt{\epsilon_\perp^2+p_z^2},\qquad
 \omega_-=\sqrt{\epsilon_\perp^2+\bar p_z^2}.
\end{equation}
The quantities $\omega_-$ and $\omega_+$ are the asymptotic in- and out-
energies because the kinetic momentum tends respectively to
$p_z-2eV_0$ and $p_z$.

The identification of positive- and negative-frequency solutions follows from
the small-$z$ behaviour
\begin{equation}
 M_{\kappa,\mu}(z)\sim z^{1/2+\mu},\qquad z\to0.
\end{equation}
As $t\to-\infty$, $z\propto e^{t/a}$ and therefore
$z^{-1/2}M_{\bar\kappa,-\bar\mu}(z)\propto e^{-i\omega_-t}$.
This is the positive-energy in-mode.  As $t\to+\infty$,
$z\propto e^{-t/a}$, so
\begin{align}
 z^{-1/2}M_{\kappa,\mu}(z)&\propto e^{-i\omega_+t},\\
 z^{-1/2}M_{\kappa,-\mu}(z)&\propto e^{+i\omega_+t}.
\end{align}
These are the positive- and negative-energy out-mode scalar components.

The field is continuous at $t=0$ and the second-order equation contains no
delta-function coefficient.  Consequently $\phi_2$ and $\dot\phi_2$ are
continuous there.  At
\begin{equation}
 z_0=2iaeV_0
\end{equation}
we therefore write the propagated in-mode as
$A_+F_++A_-F_-$, where
\begin{equation}
 f_{\rm in}=z^{-1/2}M_{\bar\kappa,-\bar\mu}(z),
 \qquad
 F_\pm=z^{-1/2}M_{\kappa,\pm\mu}(z).
\end{equation}
Solving the two matching equations gives
\begin{equation}
 A_\pm=\pm\frac{f_{\rm in}\dot F_\mp-F_\mp\dot f_{\rm in}}
 {F_+\dot F_--F_-\dot F_+}\bigg|_{t=0}.
 \label{eq:matchcoeff}
\end{equation}
The coefficients $A_+$ and $A_-$ are not themselves probabilities because the
two asymptotic scalar solutions carry different spinor normalisations.  After
reconstructing the other spinor component from Eq.~\eqref{eq:twocomp}, the
corresponding norm factors are
\begin{equation}
 \nu_\pm=|z_0^{\pm\mu}|^2
 \left[1+\frac{(\pm\omega_+-p_z)^2}{\epsilon_\perp^2}\right].
 \label{eq:spinornorms}
\end{equation}
The exact out occupation, which is the same for both spin projections, is therefore
\begin{equation}
 N^{\rm out}_{\mathbf p,\rm c}
 =\frac{|A_-|^2\nu_-}
 {|A_+|^2\nu_++|A_-|^2\nu_-}.
 \label{eq:exactN}
\end{equation}
The numerator is the negative-frequency out contribution, while the
denominator is the total asymptotic norm.

The symmetry of the result is also transparent in this gauge.  Under
$t\mapsto-t$ the vector potential satisfies
$A_{\rm c}(-t)=2V_0-A_{\rm c}(t)$.  Therefore the transformation
$p_z\mapsto2eV_0-p_z$ reverses the sign of the kinetic momentum,
$P_{\rm c}(-t)\mapsto-P_{\rm c}(t)$, without changing
$\omega_{\rm c}$.  The occupation is consequently symmetric about
\begin{equation}
 p_z=eV_0=eA_{\rm c}(0).
\end{equation}
This point is also the mode for which the longitudinal kinetic momentum
vanishes at the maximum of the electric field.

Finally,
\begin{equation}
 \int_{-\infty}^{\infty}E_{\rm c}(t)\,dt=2V_0.
\end{equation}
If $a\to0$ while $V_0=aE_0$ is held fixed, the field therefore approaches
$2V_0\delta(t)$ in the distributional sense.  Both the finite-width Whittaker
solution and this sharp-pulse limit provide useful checks on the conventions
used for the rounded problem.

\section{Rounded exponential electric pulse}\label{sec:field}

We consider a spatially homogeneous electric field directed along the
$z$-axis,
\begin{equation}
 \mathbf E(t)=E_\tau(t)\,\hat{\mathbf z},\quad
 A^\mu=(0,0,0,A_\tau(t)),\quad E_\tau=-\dot A_\tau .
 \label{eq:gauge}
\end{equation}
The rounded family is
\begin{equation}
 E_\tau(t)=E_0
 \exp\!\left[-\frac{\sqrt{t^2+\tau^2}-\tau}{a}\right],
 \qquad \tau\geq0 .
 \label{eq:roundedfield}
\end{equation}
It is even in time and satisfies $E_\tau(0)=E_0$.  For every $t\ne0$,
$\lim_{\tau\to0}E_\tau(t)=E_0e^{-|t|/a}$, so the cusp pulse is recovered
continuously.  For $\tau>0$, expansion about the maximum gives
\begin{align}
 \sqrt{t^2+\tau^2}-\tau
 &=\frac{t^2}{2\tau}-\frac{t^4}{8\tau^3}+O(t^6),\nonumber\\
 E_\tau(t)&=E_0\exp\!\left[-\frac{t^2}{2a\tau}+O(t^4)\right].
 \label{eq:centreexpansion}
\end{align}
Thus the linear cusp is replaced by a locally Gaussian cap of width
$\sqrt{a\tau}$.  At large $|t|$,
\begin{equation}
 E_\tau(t)\sim E_0e^{\tau/a}e^{-|t|/a},
 \label{eq:tails}
\end{equation}
so the exponential decay rate remains $1/a$, although the coefficient of the
tail changes.

\paragraph{Analytic structure.}
For $\tau>0$, $E_\tau$ is analytic in the strip $|\mathrm{Im}\,t|<\tau$.  Its
only finite singularities are the square-root branch points of
$\sqrt{t^2+\tau^2}$ at $t=\pm i\tau$.  As $\tau\to0$ the two branch points
pinch the real axis and produce the cusp.  For comparison, the Sauter pulse
$E_0\,\mathrm{sech}^2(t/T)$ is meromorphic, with double poles at
$t=\pm i\pi T/2$.  The distance of the nearest singularity from the real axis controls the
exponential decay of the Fourier content of the pulse.  This analytic
structure is therefore expected to control the large-momentum behaviour of the
asymptotic pair spectrum.

\paragraph{Vector potential and impulse.}
We use the gauge
\begin{equation}
 A_\tau(t)=\int_t^\infty E_\tau(s)\,ds ,
 \label{eq:vectorpotential}
\end{equation}
so that $A_\tau(+\infty)=0$ and $A_\tau(-\infty)=\mathcal I_\tau$, where the
total impulse is
\begin{equation}
 \mathcal I_\tau
 =\int_{-\infty}^{\infty}E_\tau(t)\,dt
 =2E_0\tau e^{\tau/a}K_1(\tau/a)
 =2E_0a\,g(\delta),
 \label{eq:area}
\end{equation}
where $g(\delta)\equiv\delta e^\delta K_1(\delta)$ and $\delta\equiv\tau/a$.
Here $K_1$ is the modified Bessel function of the second kind.  Since
$\delta K_1(\delta)\to1$ as $\delta\to0$, $g(0)=1$, and Eq.~\eqref{eq:area}
tends to the cusp value $2E_0a$.  The function $g$ increases monotonically.
In the cusp limit the potential reduces to the exact expression
in Eq.~\eqref{eq:exactpotential}.

\paragraph{Why three normalisations?}
Changing the rounding parameter $\tau$ does more than remove the cusp.  It can
also change quantities that are known to influence pair production
independently of smoothness.  Two are especially important: the peak field,
which sets the local strength of the non-adiabatic level mixing, and the total
impulse
\begin{equation}
 \mathcal I=\int_{-\infty}^{\infty}E(t)\,dt,
\end{equation}
which equals the total change of vector potential between the in and out
regions.  For an even pulse in the gauge $A(+\infty)=0$,
\begin{equation}
 A(0)=\frac{\mathcal I}{2}.
 \label{eq:A0impulse}
\end{equation}
The mode most strongly affected near the centre of the pulse usually has
$P(0)=p_z-eA(0)\simeq0$, so the spectral maximum lies close to
$p_z\simeq e\mathcal I/2$.  A change in impulse can therefore shift the
spectrum even if the peak field is unchanged.  Conversely, a change in the
peak field alters the strength of pair production even when the total impulse
is held fixed.  For this reason a single family would not cleanly distinguish
a genuine shape effect from changes in peak strength or total impulse.

We therefore use three complementary comparisons.  None is singled out as the
unique physical normalisation; rather, they answer three different controlled
questions.

The first is the \emph{fixed-peak family}, namely Eq.~\eqref{eq:roundedfield}
itself.  Here $E(0)=E_0$ and the asymptotic decay length $a$ are kept fixed.
The impulse is
\begin{equation}
 \mathcal I_\tau=2E_0a\,g(\delta),
\end{equation}
and increases with $\delta$.  This family answers the direct question: what
happens if the cusp is rounded while the original parameters $E_0$ and $a$
are left untouched?  The price is that the comparison mixes the effect of
rounding with a larger potential step and a larger total impulse.

The second is the \emph{fixed-impulse family},
\begin{equation}
 \widehat E_\tau(t)=\frac{E_0}{g(\delta)}
 \exp\!\left[-\frac{\sqrt{t^2+\tau^2}-\tau}{a}\right].
 \label{eq:fixedarea}
\end{equation}
It satisfies
\begin{equation}
 \int_{-\infty}^{\infty}\widehat E_\tau(t)\,dt=2E_0a,
\end{equation}
so the in-to-out potential step and the approximate position
$p_z\simeq eA(0)$ of the spectral maximum remain fixed.  The compensating
change is a reduction of the peak field,
\begin{equation}
 \widehat E_\tau(0)=\frac{E_0}{g(\delta)}.
\end{equation}
This family therefore shows what rounding does when the integrated field $\mathcal I$ is kept
constant, but it deliberately allows the maximum field strength to decrease.

The third is the \emph{fixed peak-and-impulse} family.  It keeps both
$E(0)=E_0$ and $\mathcal I=2E_0a$ fixed and compensates for the broader central
cap by shortening the decay length:
\begin{equation}
 \widetilde E_\tau(t)=E_0
 \exp\!\left[-\frac{\sqrt{t^2+\tau^2}-\tau}{a_s}\right],
 \qquad a_s\,g(\tau/a_s)=a .
 \label{eq:shapefamily}
\end{equation}
For fixed $\tau$, the impulse of this profile is a strictly increasing
function of $a_s$: increasing $a_s$ increases the field pointwise for every
$t\ne0$.  It rises from zero as $a_s\to0$ and without bound as
$a_s\to\infty$, so the equation has a unique positive solution.  Since
$g\geq1$, that solution also satisfies $a_s\leq a$.  In this comparison the
strength at the pulse centre and the total potential step are identical to
those of the cusp.  The remaining
difference is therefore mainly geometric: a smoother and broader cap is
balanced by shorter exponential tails.  Of the three families, this is the
most direct test of pulse shape at fixed peak strength and fixed impulse.

The three comparisons are useful precisely because they separate effects that
would otherwise be conflated.  If a feature moves in the fixed-peak family but
not in the fixed-impulse family, the change can be traced to the altered
impulse.  If a yield is strongly reduced in the fixed-impulse family, the
reduced peak field is a natural explanation.  A change that remains in the
fixed peak-and-impulse family is the clearest indication of sensitivity to the
shape of the pulse itself.

\begin{figure}[tbp]
\centering
\includegraphics[width=\textwidth]{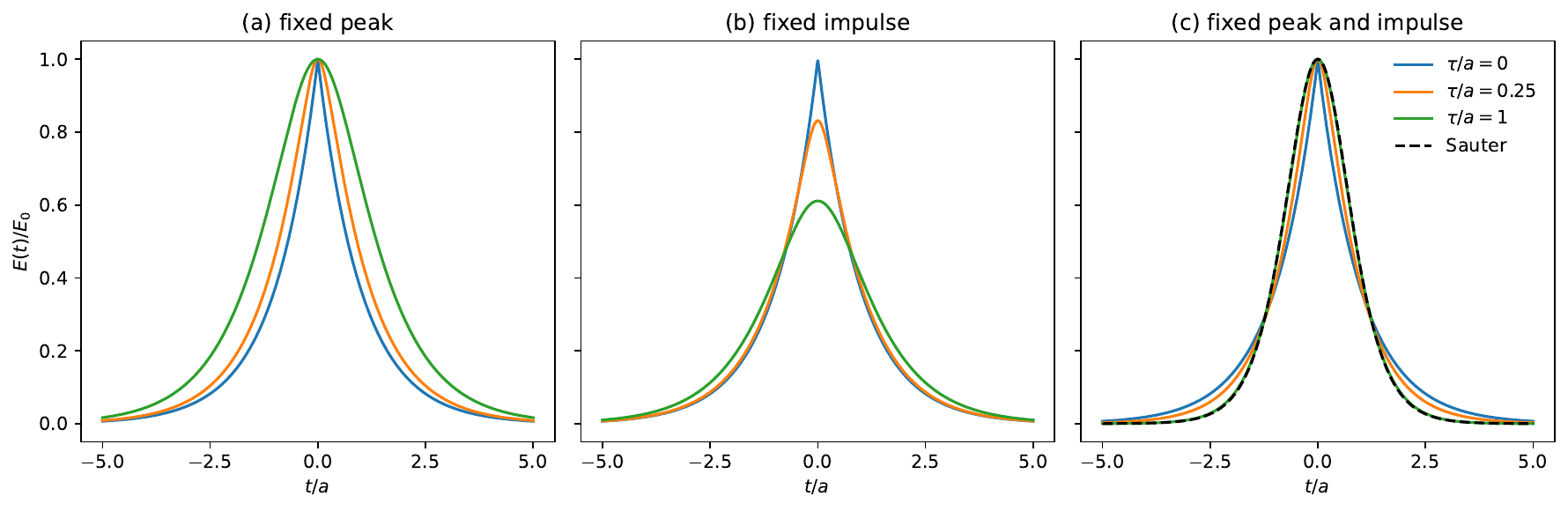}
\caption{Electric-field profiles of (a) the fixed-peak, (b) the fixed-impulse
and (c) the fixed peak-and-impulse families for
$\delta=\tau/a=0$, $0.25$ and $1$.  The dashed curve in (c) is the Sauter
pulse $E_0\,\mathrm{sech}^2(t/a)$, which has the same peak and impulse as
the cusp.  Only three rounded-family profiles are shown to keep the comparison
visually clear.}
\label{fig:fields}
\end{figure}

The Sauter pulse $E_0\,\mathrm{sech}^2(t/a)$ has the same peak $E_0$ and the
same impulse $2E_0a$ as the cusp and therefore provides an additional smooth
reference for the third comparison.  In all three rounded families we label a
member by $\delta=\tau/a$, where $a$ is the decay length of the cusp pulse.
Table~\ref{tab:families} summarises how the three controlled quantities change.  The profiles of the three families are shown in Fig.~\ref{fig:fields}.

\begin{table}[tbp]
\centering
\caption{Parameters of the three pulse families as functions of
$\delta=\tau/a$: impulse of the fixed-peak family, peak of the fixed-impulse
family, and decay length of the fixed peak-and-impulse family.}
\begin{tabular}{@{}ccccccc@{}}
\toprule
$\delta$ & $0$ & $0.10$ & $0.25$ & $0.50$ & $0.75$ & $1.00$ \\ \midrule
$\mathcal I_\tau/(2E_0a)=g(\delta)$
&1.0000&1.0890&1.2028&1.3655&1.5077&1.6362\\
$\widehat E_\tau(0)/E_0=1/g(\delta)$
&1.0000&0.9183&0.8314&0.7323&0.6633&0.6112\\
$a_s/a$
&1.0000&0.9116&0.8031&0.6620&0.5558&0.4744 \\ \bottomrule
\end{tabular}
\label{tab:families}
\end{table}

\subsection{Convergence of the field and potential to the cusp}\label{sec:cusplimit}

Because $\sqrt{t^2+\tau^2}\geq|t|$, every member of the fixed-peak family obeys
$0<E_\tau(t)\leq e^{\tau/a}E_0e^{-|t|/a}$.  Dominated convergence therefore
gives
\begin{align}
 &\int_{-\infty}^{\infty}
 |E_\tau(t)-E_{\rm c}(t)|\,dt\longrightarrow0,\nonumber\\
 &\sup_t|A_\tau(t)-A_{\rm c}(t)|
 \leq\int_{-\infty}^{\infty}
 |E_\tau(s)-E_{\rm c}(s)|\,ds\longrightarrow0 .
 \label{eq:L1field}
\end{align}
The same field and potential convergence holds for the other two families,
because $1/g(\delta)\to1$ and $a_s\to a$ as $\tau\to0$.  The asymptotic
potential step therefore tends to the cusp value and the rounded pulse
approaches the cusp uniformly at the level of the vector potential.

The derivatives do not converge uniformly near the origin.  For every
$\tau>0$ one has $\dot E_\tau(0)=0$, whereas the cusp has one-sided derivatives
$+E_0/a$ and $-E_0/a$.  This distinction is important: the field and vector
potential can converge very well while their high-frequency behaviour still
remembers the loss of differentiability at $t=0$.

\section{Dirac field and quantum-kinetic equations}\label{sec:kinetic}

In units $\hbar=c=1$ and with metric
$\eta^{\mu\nu}=\mathrm{diag}(+---)$, the minimally coupled Dirac equation is
\begin{equation}
 \left[i\gamma^\mu(\partial_\mu+ieA_\mu)-m\right]\Psi=0.
 \label{eq:dirac}
\end{equation}
Because the background is spatially homogeneous, the canonical momentum
$\mathbf p=(\mathbf p_\perp,p_z)$ is conserved and each momentum mode evolves
independently.  The field changes only the longitudinal kinetic momentum,
\begin{equation}
 P(t)=p_z-eA(t),
 \qquad
 \epsilon_\perp=\sqrt{m^2+p_\perp^2},
 \qquad
 \omega(\mathbf p,t)=\sqrt{\epsilon_\perp^2+P^2(t)}.
 \label{eq:omega}
\end{equation}
For a fixed spin projection the mode equation is a two-level Dirac problem
with instantaneous energies $+\omega$ and $-\omega$.  The spin decouples: the two spin projections obey identical equations, so everything below holds for either of them, and spin enters only through the degeneracy factor $2$ in the density, Eq.~\eqref{eq:totaldensity}.

\subsection{From Bogoliubov amplitudes to the kinetic equations}

Let $U_{\mathbf p}(t)$ and $V_{\mathbf p}(t)$ denote instantaneous
positive- and negative-energy eigenspinors, with phases fixed by the
parallel-transport condition
$iU_{\mathbf p}^{\dagger}\dot U_{\mathbf p}
=iV_{\mathbf p}^{\dagger}\dot V_{\mathbf p}=0$,
so that the diagonal Berry connections vanish.  A mode that begins in the vacuum can be
expanded as
\begin{equation}
 \psi_{\mathbf p}(t)=
 \alpha_{\mathbf p}(t)U_{\mathbf p}(t)e^{-i\theta_{\mathbf p}(t)}
 +\beta_{\mathbf p}(t)V_{\mathbf p}(t)e^{+i\theta_{\mathbf p}(t)},
 \qquad
 \theta_{\mathbf p}(t)=\int^t\omega(\mathbf p,t')\,dt'.
 \label{eq:bogexpansion}
\end{equation}
The coefficients $\alpha_{\mathbf p}$ and $\beta_{\mathbf p}$ measure the
mixing of the instantaneous positive- and negative-energy subspaces.  Their
normalisation follows from preservation of the fermionic anticommutation
relations,
\begin{equation}
 |\alpha_{\mathbf p}|^2+|\beta_{\mathbf p}|^2=1.
 \label{eq:bogonorm}
\end{equation}

The time dependence of the eigenspinors is generated by
$\dot P=eE(t)$.  Projecting the Dirac equation onto the instantaneous
eigenspinors gives the standard fermionic Bogoliubov system\cite{Schmidt1998,Kluger1991,Hebenstreit2010,Fedotov2011}, with a conventional choice of
their relative phase,
\begin{subequations}\label{eq:bogo}
\begin{align}
 \dot\alpha_{\mathbf p}
 &=\frac12Q_{\mathbf p}\,
   \beta_{\mathbf p}e^{2i\theta_{\mathbf p}},\\
 \dot\beta_{\mathbf p}
 &=-\frac12Q_{\mathbf p}\,
   \alpha_{\mathbf p}e^{-2i\theta_{\mathbf p}},
\end{align}
\end{subequations}
where the non-adiabatic coupling is
\begin{equation}
 Q_{\mathbf p}(t)=
 \frac{eE(t)\epsilon_\perp}{\omega^2(\mathbf p,t)}.
 \label{eq:Q}
\end{equation}
This expression has a simple interpretation.  A time-independent field basis
would have $Q_{\mathbf p}=0$ and no positive--negative energy mixing.  The
mixing is strongest when $E(t)$ is large and when the instantaneous energy gap
$2\omega$ is small.  In particular, for fixed $p_\perp$ the gap is smallest
when the kinetic longitudinal momentum $P(t)$ passes through zero.

The instantaneous Bogoliubov particle number, which is the same for either spin projection, is
\begin{equation}
 N_{\mathbf p}(t)=|\beta_{\mathbf p}(t)|^2.
\end{equation}
To remove the rapidly oscillating phases from the numerical problem, define
\begin{equation}
 C_{\mathbf p}=
 \alpha_{\mathbf p}\beta_{\mathbf p}^{*}e^{-2i\theta_{\mathbf p}},
 \qquad
 u_{\mathbf p}=-2\,\mathrm{Re}\,C_{\mathbf p},
 \qquad
 v_{\mathbf p}=2\,\mathrm{Im}\,C_{\mathbf p}.
 \label{eq:uvdefinitions}
\end{equation}
Differentiating these quantities and using
Eqs.~\eqref{eq:bogo} gives the real quantum-kinetic system
\begin{subequations}\label{eq:qke}
\begin{align}
 \dot N_{\mathbf p} &=\frac{1}{2}Q_{\mathbf p}u_{\mathbf p},
 \label{eq:qkeN}\\
 \dot u_{\mathbf p} &=Q_{\mathbf p}(1-2N_{\mathbf p})
                     -2\omega v_{\mathbf p},
 \label{eq:qkeu}\\
 \dot v_{\mathbf p} &=2\omega u_{\mathbf p}.
 \label{eq:qkev}
\end{align}
\end{subequations}
Equations~\eqref{eq:qke} are therefore not an additional approximation to the
Dirac equation for a spatially homogeneous field; they are a convenient
rewriting of the Bogoliubov evolution.

The factor $1-2N_{\mathbf p}$ in Eq.~\eqref{eq:qkeu} follows directly from the
normalisation \eqref{eq:bogonorm}, since
\begin{equation}
 1-2N_{\mathbf p}
 =|\alpha_{\mathbf p}|^2-|\beta_{\mathbf p}|^2 .
\end{equation}
The source term cannot be
interpreted as a simple positive production rate, because $u_{\mathbf p}$ and
$v_{\mathbf p}$ retain phase coherence and can change sign.

The same normalisation produces an exact invariant.  From
Eq.~\eqref{eq:uvdefinitions},
\begin{align}
 &(1-2N_{\mathbf p})^2+u_{\mathbf p}^2+v_{\mathbf p}^2\nonumber\\
 &\hspace{1.2cm}
 =\left(|\alpha_{\mathbf p}|^2-|\beta_{\mathbf p}|^2\right)^2
  +4|\alpha_{\mathbf p}\beta_{\mathbf p}|^2
 =1.
 \label{eq:invariant}
\end{align}
This identity both enforces $0\leq N_{\mathbf p}\leq1$ and provides a sensitive
check on the numerical integration.

Vacuum initial conditions are imposed in the remote past,
\begin{equation}
 N_{\mathbf p}(-\infty)=u_{\mathbf p}(-\infty)
 =v_{\mathbf p}(-\infty)=0.
\end{equation}
After the field has vanished, $Q_{\mathbf p}\to0$ and
$\dot N_{\mathbf p}\to0$.  The asymptotic spectrum is therefore
\begin{equation}
 N_{\mathbf p}^{\rm out}
 =\lim_{t\to+\infty}N_{\mathbf p}(t),
 \label{eq:outnumber}
\end{equation}
which is the same $|\beta_{\mathbf p}|^2$ obtained by matching exact in- and
out-solutions.

\subsection{Continuity of the out spectrum in the cusp limit}

The convergence of the rounded field and vector potential is strong enough to
carry over to the mode evolution.  A transparent way to see this is to set
\begin{equation}
 w_{\mathbf p}=1-2N_{\mathbf p},
 \qquad
 \mathbf y_{\mathbf p}=(u_{\mathbf p},v_{\mathbf p},w_{\mathbf p})^{T}.
\end{equation}
Equations~\eqref{eq:qke} become the linear system
\begin{equation}
 \dot{\mathbf y}_{\mathbf p}
 =
 \begin{pmatrix}
 0&-2\omega&Q_{\mathbf p}\\
 2\omega&0&0\\
 -Q_{\mathbf p}&0&0
 \end{pmatrix}
 \mathbf y_{\mathbf p}.
 \label{eq:blochsystem}
\end{equation}
The coefficient matrix, which we denote $\mathsf M_{\mathbf p}(t)$, is
antisymmetric, which is another way of seeing that $|\mathbf y_{\mathbf p}|=1$
is preserved.

\begingroup
We now show that, for fixed $\mathbf p$,
$N^{\rm out}_{\mathbf p}(\tau)\to N^{\rm out}_{\mathbf p}(0)$ as $\tau\to0$.
The argument is given for the fixed-peak family \eqref{eq:roundedfield}; it
applies with trivial changes to the other two families, whose parameters
converge to the cusp values as $\tau\to0$.  It also yields an explicit bound.

\emph{Step 1: equation for the difference.}  Let $\mathbf y_\tau$ and
$\mathbf y_0$ be the solutions of Eq.~\eqref{eq:blochsystem} for the rounded
and the cusp field at the same $\mathbf p$, with coefficient matrices
$\mathsf M_\tau$ and $\mathsf M_0$.  Both start from the vacuum,
$\mathbf y=(0,0,1)^T$, as $t\to-\infty$.  The difference
$\mathbf d=\mathbf y_\tau-\mathbf y_0$ then obeys
\begin{equation}
 \dot{\mathbf d}=\mathsf M_\tau\,\mathbf d
 +(\mathsf M_\tau-\mathsf M_0)\,\mathbf y_0,
 \qquad \mathbf d(-\infty)=\mathbf 0 .
 \label{eq:diffeq}
\end{equation}

\emph{Step 2: antisymmetry removes any growth factor.}  Taking the scalar
product of Eq.~\eqref{eq:diffeq} with $\mathbf d$, the first term drops out
because $\mathsf M_\tau$ is antisymmetric, $\mathbf d\cdot\mathsf M_\tau\mathbf d=0$.
Hence
\begin{equation}
 \frac{d}{dt}|\mathbf d|^2
 =2\,\mathbf d\cdot(\mathsf M_\tau-\mathsf M_0)\mathbf y_0
 \le 2|\mathbf d|\,|(\mathsf M_\tau-\mathsf M_0)\mathbf y_0| ,
\end{equation}
so that $d|\mathbf d|/dt\le|(\mathsf M_\tau-\mathsf M_0)\mathbf y_0|$
(apply the argument to $\sqrt{|\mathbf d|^2+\varepsilon^2}$ and let
$\varepsilon\to0$) and
\begin{equation}
 |\mathbf d(t)|\le\int_{-\infty}^{t}
 |(\mathsf M_\tau-\mathsf M_0)\mathbf y_0|\,ds .
 \label{eq:dbound}
\end{equation}
Since $N=(1-w)/2$, this gives
\begin{equation}
 \bigl|N^{\rm out}_{\mathbf p}(\tau)-N^{\rm out}_{\mathbf p}(0)\bigr|
 \le\frac12\int_{-\infty}^{\infty}
 |(\mathsf M_\tau-\mathsf M_0)\mathbf y_0|\,dt .
 \label{eq:Nbound}
\end{equation}
A generic norm-based Gronwall estimate\cite{Hartman2002} would introduce an unnecessary exponential growth factor.  Here antisymmetry makes the homogeneous evolution orthogonal, so no such factor is needed.

\emph{Step 3: the integrand.}  Write $\Delta Q=Q_{\mathbf p,\tau}-Q_{\mathbf p,0}$,
$\Delta\omega=\omega_{\mathbf p,\tau}-\omega_{\mathbf p,0}$ and
$\mathbf y_0=(u_0,v_0,w_0)^T$.  Then
\begin{equation}
 (\mathsf M_\tau-\mathsf M_0)\mathbf y_0
 =\bigl(-2\Delta\omega\,v_0+\Delta Q\,w_0,\;2\Delta\omega\,u_0,\;-\Delta Q\,u_0\bigr)^T .
\end{equation}
Using $|\mathbf y_0|=1$ and $u_0^2+v_0^2=4|\alpha_0\beta_0|^2\le4N_0$, where
$N_0$ is the cusp occupation at time $t$,
\begin{equation}
 |(\mathsf M_\tau-\mathsf M_0)\mathbf y_0|
 \le|\Delta Q|+4|\Delta\omega|\sqrt{N_0(t)} .
 \label{eq:integrand}
\end{equation}

\emph{Step 4: the integral vanishes as $\tau\to0$.}  Take $0<\tau\le a$.
(i)~By Eq.~\eqref{eq:roundedfield}, $E_\tau(t)\le E_0e^{\tau/a}e^{-|t|/a}$ and
$E_\tau(t)\to E_0e^{-|t|/a}$ for every $t$.  By dominated convergence
$A_\tau(t)=\int_t^\infty E_\tau\,ds\to A_{\rm c}(t)$ as well.  Since $Q_{\mathbf p}$ and
$\omega$ are continuous functions of $E$ and $A$ at fixed $\mathbf p$, both
$\Delta Q$ and $\Delta\omega$ tend to zero at every $t$.
(ii)~Because $\omega\ge\epsilon_\perp\ge m$, $|Q_{\mathbf p}|\le eE/m$, so
$|\Delta Q|\le C_1e^{-|t|/a}$ with $C_1$ independent of $\tau$.  The function
$\omega$ is $1$-Lipschitz in $P$, so $|\Delta\omega|\le e|A_\tau-A_{\rm c}|$.  For
$t\ge0$ both potentials are $O(e^{-t/a})$, so $|\Delta\omega|\le C_2e^{-t/a}$.  For
$t<0$ the difference is bounded by a constant, but then
$\sqrt{N_0}=|\beta_0|\le\tfrac12\int_{-\infty}^{t}|Q_{\mathbf p,0}|\,ds\le C_3e^{t/a}$,
which follows from Eq.~\eqref{eq:bogo} and $|\alpha|\le1$.  Hence the right-hand side
of Eq.~\eqref{eq:integrand} is bounded by $C\,e^{-|t|/a}$, with $C$ independent of
$\tau$ and integrable over the real line.
(iii)~By dominated convergence the integral in Eq.~\eqref{eq:Nbound} tends to
zero, which proves
\begin{equation}
 \lim_{\tau\to0}N_{\mathbf p}^{\rm out}(\tau)
 =N_{\mathbf p}^{\rm out}(0).
 \label{eq:numbercusplimit}
\end{equation}
\endgroup
The convergence is pointwise in momentum.  It need not be uniform at
arbitrarily large momentum because the high-energy spectrum is sensitive to
the different analytic structure of a cusp and a smooth pulse
(Sec.~\ref{sec:uv}).

\subsection{Finite-time particle number}

The quantity $N_{\mathbf p}(t)$ is the conventional instantaneous, or
lowest-order adiabatic, particle number\cite{Diez2023}.  It should not be read literally as
the number of real particles present in the original pulse at the intermediate
time $t$.  A useful operational
interpretation\cite{Ilderton2022} is that its value at $t=t_*$
equals the out spectrum of a \emph{different} background: the field follows
the original pulse up to $t_*$ and is then switched off instantaneously, with
the vector potential frozen at $A(t_*)$.  Changing $t_*$
therefore changes the truncated background whose out-state is being
calculated.

This distinction is important because an abrupt switch-off itself contains
high-frequency components and can generate sizeable transient oscillations\cite{AleksandrovSevostyanovShabaev2025}.  Superadiabatic bases can reduce the
basis dependence of the transient number but do not turn it into a unique
intermediate-time observable\cite{DabrowskiDunne2014}.  The asymptotic
quantity $N_{\mathbf p}^{\rm out}$, for which the background has completely
switched off, is the physical particle spectrum used for the main comparisons.

For numerical work we introduce
\begin{gather}
 x=mt,\qquad \alpha=ma,\qquad \delta=\tau/a,\qquad
 \mathcal E_0=\frac{eE_0}{m^2},\nonumber\\
 q_z=\frac{p_z}{m},\qquad
 \mathbf q_\perp=\frac{\mathbf p_\perp}{m},\qquad
 \mathcal A=\frac{eA}{m}.
 \label{eq:dimensionless}
\end{gather}
The dynamics is controlled by
$(\alpha,\mathcal E_0,\delta,q_z,q_\perp)$, with
$d\mathcal A/dx=-eE/m^2$.

\paragraph{Numerical evaluation and exact benchmark.}
The vector potential and Eqs.~\eqref{eq:qke} were integrated together with an
adaptive high-order Runge--Kutta method over a time interval for which the
field was negligible at both ends.  The invariant \eqref{eq:invariant} was
monitored throughout.  Momentum integrals were evaluated by
Gauss--Legendre quadrature with the momentum cutoffs enlarged until the quoted
densities were stable; the large-momentum analysis used a longer time window
and tighter tolerances.  These numerical choices change the reported spectra
by much less than the line width of the figures.

At $\tau=0$ the numerical evolution can be compared directly with the exact
Whittaker result \eqref{eq:exactN}.  Table~\ref{tab:benchmark} gives
representative modes for three pulse lengths.  The relative difference never
exceeds $1.2\times10^{-9}$, showing that the quantum-kinetic evolution
reproduces the exact cusp solution far beyond graphical accuracy.

\begin{table}[tbp]
\centering
\caption{Exact out spectrum of the cusp pulse ($\mathcal E_0=1$) compared with
the quantum-kinetic result.  The maximum of the longitudinal spectrum lies
near $q_z=\alpha\mathcal E_0=eA_{\rm c}(0)/m$.}
\begin{tabular}{@{}ccccc@{}}
\toprule
$\alpha=ma$ & $q_\perp$ & $q_z$ & $N^{\rm out}_{\mathbf p}$ (exact) & relative difference \\ \midrule
0.5 & 0 & $-1$  & $1.546590064\times10^{-3}$ & $1.1\times10^{-12}$\\
0.5 & 0 & $0.5$ & $5.582560888\times10^{-2}$ & $4.3\times10^{-13}$\\
0.5 & 1 & $0.5$ & $1.389240312\times10^{-2}$ & $9.2\times10^{-14}$\\
1   & 0 & $-1$  & $6.468826537\times10^{-5}$ & $2.5\times10^{-10}$\\
1   & 0 & $1$   & $5.086169102\times10^{-2}$ & $3.8\times10^{-12}$\\
1   & 0 & $4$   & $5.183009904\times10^{-6}$ & $4.2\times10^{-11}$\\
1   & 1 & $1$   & $8.688597214\times10^{-3}$ & $2.1\times10^{-11}$\\
2   & 0 & $0$   & $3.293097670\times10^{-5}$ & $1.2\times10^{-9}$\\
2   & 0 & $2$   & $4.624892632\times10^{-2}$ & $1.3\times10^{-12}$\\
2   & 1 & $2$   & $5.189980231\times10^{-3}$ & $9.2\times10^{-12}$ \\ \bottomrule
\end{tabular}
\label{tab:benchmark}
\end{table}

The benchmark samples the vicinity of the spectral maximum as well as the
wings, includes nonzero transverse momentum, and spans three values of the
pulse length $ma$.  The uniformly small differences therefore show that the
agreement is not restricted to a single favourable mode.  This provides the
numerical validation needed before applying the same kinetic evolution to the
rounded pulses, for which no corresponding closed-form solution is available.

Unless stated otherwise we use
\begin{equation}
 \alpha=ma=1,\qquad \mathcal E_0=eE_0/m^2=1 ,
 \label{eq:parameters}
\end{equation}
and vary $\delta$ between $0$ and $1$.

\section{Results}\label{sec:results}

\subsection{Finite-time momentum spectra in the cusp representation}
\label{sec:finite-momentum}

\begin{figure}[tbp]
\centering
\includegraphics[width=\textwidth]{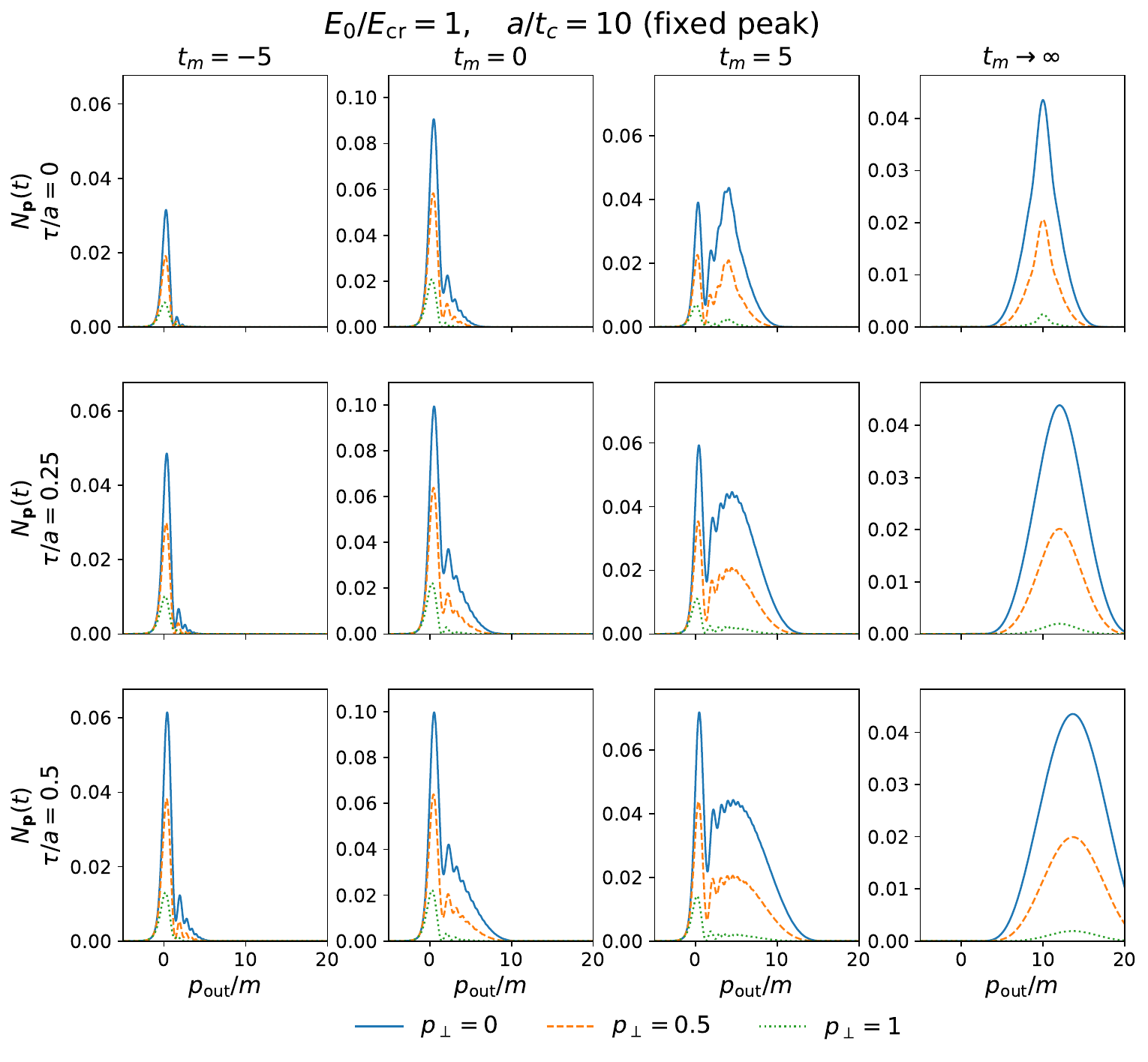}
\caption{Instantaneous adiabatic occupation number as a function of
$p_{\rm out}(t_m)/m$ for $E_0/E_{\rm cr}=1$ and $a/t_c=10$ in the fixed-peak
family.  Rows correspond to $\tau/a=0$, $0.25$ and $0.5$; columns correspond
to $t_m=-5$, $0$, $5$ and the asymptotic limit.  In every panel the curves are
$p_\perp/m=0$ (solid), $0.5$ (dashed) and $1$ (dotted), generated by sweeping
the longitudinal canonical momentum $p_z$ at fixed $t_m$.  The first row uses
the exact cusp limit and reproduces the momentum-space form found in the cusp
calculation.}
\label{fig:finite-momentum}
\end{figure}

To connect the rounded calculation directly with the exact cusp analysis, we
first display the finite-time spectrum in the same representation used for the
cusp calculation: at each fixed snapshot time $t_m$ the conserved longitudinal
canonical momentum $p_z$ is swept continuously and the horizontal coordinate
is the instantaneous kinetic momentum
$p_{\rm out}(t_m)=p_z-eA(t_m)$.  Figure~\ref{fig:finite-momentum} uses
$E_0/E_{\rm cr}=1$ and $a/t_c=10$, where
$E_{\rm cr}=m^2/e$ and $t_c=1/m$, with
$p_\perp/m=0,0.5,1$.  The first row ($\tau=0$) reproduces the characteristic
cusp profiles: a narrow early peak, a multi-peak transient spectrum around and
after the pulse maximum, and a single shifted out-spectrum peak.  This
reproduction provides a useful visual check that the quantum-kinetic and exact
cusp descriptions use the same momentum convention.

The second and third rows show fixed-peak rounded pulses with
$\tau/a=0.25$ and $0.5$.  The transient multiple-peak structure survives the
rounding and becomes smoother rather than disappearing.  It therefore cannot
be attributed uniquely to the non-differentiability at $t=0$.  The late-time peak moves to larger canonical momentum as $\tau$ increases
because, in the fixed-peak family, rounding increases the impulse.  The
finite-time panels represent abruptly truncated auxiliary backgrounds; only
the $t_m\to\infty$ column is the out spectrum of the complete pulse.

\subsection{Asymptotic spectra near the maximum}\label{sec:spectra}

\begin{figure}[tbp]
\centering
\includegraphics[width=\textwidth]{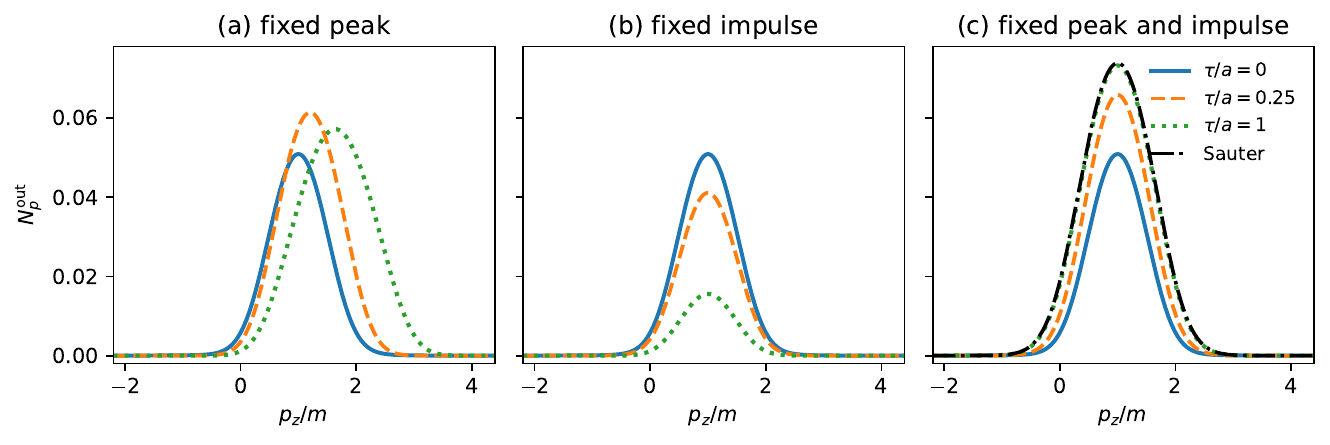}
\caption{Asymptotic longitudinal spectra ($q_\perp=0$, $ma=1$,
$eE_0/m^2=1$) for (a) fixed peak, (b) fixed impulse and (c) fixed peak and
impulse.  To keep the comparison visually clear, only the representative
members $\delta=\tau/a=0$, $0.25$ and $1$ are shown; the dashed curve in (c)
is the Sauter pulse with the same peak and impulse.  The spectral shift in
(a) follows the growth of $eA_\tau(0)$ and is absent in (b) and (c).}
\label{fig:spectra}
\end{figure}

Figure~\ref{fig:spectra} shows the longitudinal out spectra ($q_\perp=0$) of
the three families.  For the cusp the maximum is $N^{\rm out}=0.0509$ at
$q_z=1$, where the kinetic momentum vanishes at the centre of the pulse.

\emph{Fixed peak.}  The maximum moves from $q_z=1.00$ to $q_z\simeq1.63$ at
$\delta=1$.  This closely tracks $eA_\tau(0)/m=g(\delta)$, half the
dimensionless impulse.  The height of the maximum changes non-monotonically,
from $0.0509$ to about $0.0615$ at $\delta=0.25$--$0.5$ and $0.0572$ at
$\delta=1$.  These changes mix the effect of the shape with that of the
growing potential step.

\emph{Fixed impulse.}  The maximum stays at $q_z=1$ but decreases
monotonically to $0.0156$ at $\delta=1$.  The spectral shift in panel (a) is
therefore a consequence of the changed impulse.  The reduction mainly
reflects the lower peak field: $\widehat E_\tau(0)=0.61E_0$ at $\delta=1$.

\emph{Fixed peak and impulse.}  When only the shape changes, rounding
\emph{increases} the maximum monotonically, from $0.0509$ for the cusp to
$0.0591$, $0.0658$, $0.0708$ and $0.0732$ at $\delta=0.1$, $0.25$, $0.5$ and
$1$.  It approaches the value $0.0738$ for the Sauter pulse with the same peak
and impulse.  At fixed peak and area, the cusp is the \emph{least} efficient
member of the family near the spectral maximum.  Its field falls away linearly
from the peak, so the time spent near the maximum field is shorter than for a
rounded cap with shorter tails.

\subsection{Ultraviolet tail: the signature of the cusp}\label{sec:uv}

In this context, \emph{ultraviolet} means the large-energy or large-momentum
part of the asymptotic spectrum.  The ultraviolet tail is therefore the
behaviour of $N_{\mathbf p}^{\rm out}$ when
$\omega_0=\omega(\mathbf p,0)$ becomes much larger than all low-energy scales
such as $m$, $1/a$ and $\sqrt{eE_0}$.  This region is useful because rapid
oscillations suppress contributions from the smooth, slowly varying parts of
the pulse.  What remains is particularly sensitive to non-analytic points and
to the singularities of the analytically continued field.

\begin{figure}[tbp]
\centering
\includegraphics[width=\textwidth]{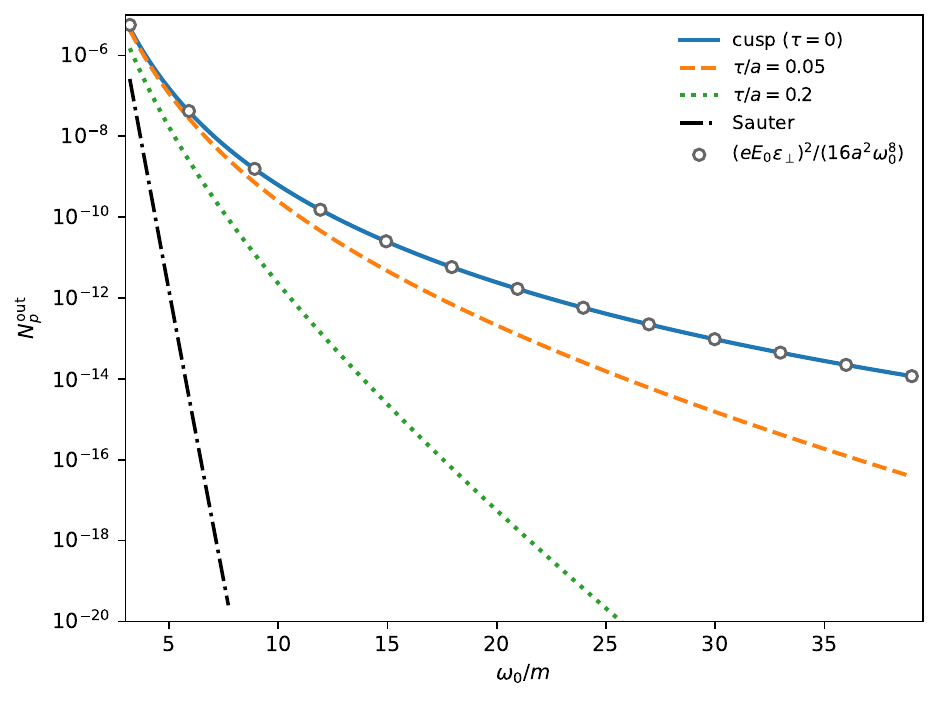}
\caption{Ultraviolet, or large-energy, tail of the out spectrum
($q_\perp=0$, $ma=1$, $eE_0/m^2=1$), plotted against
$\omega_0=\omega(\mathbf p,0)$.  To avoid overcrowding, only two
representative rounded pulses ($\tau/a=0.05$ and $0.2$) are shown alongside
the cusp and the Sauter pulse.  Open circles show the asymptotic cusp
formula~\eqref{eq:cusptail}.  The cusp follows a power law, while rounding
introduces an exponential factor governed by the distance $\tau$ of the
nearest branch point from the real time axis.  The plotted range is bounded
below by $N^{\rm out}=10^{-20}$, the level above which halving the integrator
tolerances changes the result by less than $10^{-6}$ in relative terms;
tabulated values below that level are solver noise and are left blank in the
accompanying data file.}
\label{fig:uv}
\end{figure}

There are two practical ways to identify the tail.  A power law
$N\propto\omega_0^{-s}$ appears approximately as a straight line of slope
$-s$ on a log--log plot.  An exponential law
$N\propto e^{-\kappa\omega_0}$ appears approximately as a straight line on a
semi-logarithmic plot, after any slowly varying algebraic prefactor has been
removed.  These diagnostics distinguish the cusp from every member with
$\tau>0$.  The computed tails of the cusp, two rounded pulses and the Sauter pulse are shown in Fig.~\ref{fig:uv}.

At $|\mathbf p|\gg m$ the occupation is small, so the kinetic equations can
be linearised.  To leading order the Bogoliubov coefficient is
\begin{equation}
 \beta_{\mathbf p}\simeq-\frac12\int_{-\infty}^{\infty}dt\,
 Q_{\mathbf p}(t)e^{-2i\theta_{\mathbf p}(t)},
 \qquad
 \theta_{\mathbf p}(t)=\int_0^t\omega(\mathbf p,s)\,ds .
 \label{eq:firstorder}
\end{equation}
The phase oscillates rapidly when $\omega_0$ is large.  Repeated integration
by parts then suppresses contributions from portions of the integrand that are
smooth.  A discontinuity in a derivative interrupts this cancellation and
leaves a boundary term, producing an algebraic tail.

For the cusp, $Q_{\mathbf p}$ is continuous but
$\dot Q_{\mathbf p}$ jumps at $t=0$ by
\begin{equation}
 \Delta\dot Q=
 -\frac{2eE_0\epsilon_\perp}{a\omega_0^2},
 \qquad
 \omega_0=
 \sqrt{\epsilon_\perp^2+(p_z-eV_0)^2}.
\end{equation}
Integrating Eq.~\eqref{eq:firstorder} twice by parts isolates the contribution
of this jump and gives
\begin{equation}
 |\beta_{\mathbf p}|
 \simeq\frac{|\Delta\dot Q|}{8\omega_0^2},
\end{equation}
hence
\begin{equation}
 N^{\rm out}_{\mathbf p}\simeq
 \frac{(eE_0\epsilon_\perp)^2}
 {16\,a^2\,\omega_0^8},
 \qquad \omega_0\to\infty .
 \label{eq:cusptail}
\end{equation}
For fixed $p_\perp$, this is an $\omega_0^{-8}$ tail.  Numerically, the cusp
curve in Fig.~\ref{fig:uv} approaches this prediction closely: the ratio of the computed spectrum
to Eq.~\eqref{eq:cusptail} is $0.995$ at $\omega_0=12m$ and $0.9996$ at
$\omega_0=38m$.

The rounded pulses behave differently.  For every $\tau>0$ the field is
analytic in the strip $|\mathrm{Im}\,t|<\tau$, and the nearest singularities
are the branch points at $t=\pm i\tau$.  The integration contour in
Eq.~\eqref{eq:firstorder} can then be displaced away from the real axis until
it approaches those branch points, so the occupation acquires the factor
$|e^{2i\omega_0(i\tau)}|^2=e^{-4\tau\omega_0}$.  The algebraic prefactor is
\emph{not} the one carried by the cusp, so the two laws must be stated
separately:
\begin{equation}
 N^{\rm out}_{\mathbf p,\rm c}\simeq
 \frac{(eE_0\epsilon_\perp)^2}{16\,a^2\,\omega_0^8},
 \qquad
 N^{\rm out}_{\mathbf p,\tau}\sim
 C\,\omega_0^{-s}e^{-4\tau\omega_0},
 \quad s\simeq7 .
 \label{eq:roundedtail}
\end{equation}

The exponent follows from the Fourier transform of the rounded profile.  With
$R=\sqrt{a^{-2}+\Omega^2}$,
\begin{equation}
 \widetilde E_\tau(\Omega)=
 \frac{2E_0e^{\tau/a}(\tau/a)}{R}\,K_1(\tau R),
 \label{eq:fieldtransform}
\end{equation}
and the large-argument form of $K_1$ gives
$\widetilde E_\tau(\Omega)\sim\Omega^{-3/2}e^{-\tau\Omega}$.  The leading
transition amplitude carries a further factor $\omega_0^{-2}$ and is evaluated
at $\Omega\simeq2\omega_0$, so
\begin{equation}
 N^{\rm out}_{\mathbf p,\tau}\sim\omega_0^{-7}e^{-4\tau\omega_0},
 \label{eq:roundedasymptotic}
\end{equation}
which fixes both the algebraic power and the decay rate.

Fitting the computed tails to $N_{\mathbf p}^{\rm out}\sim
c\,\omega_0^{-s}e^{-\kappa\omega_0}$ over $12m\leq\omega_0\lesssim40m$ (for $\delta=0.2$ only up to $\omega_0\simeq25m$, where the tail reaches the numerical floor $10^{-20}$) gives
$m\kappa=0.0706$, $0.1930$, $0.3955$ and $0.7968$ for
$\delta=0.02$, $0.05$, $0.1$ and $0.2$, against the predicted
$4m\tau=0.08$, $0.2$, $0.4$ and $0.8$, with fitted powers
$s=7.64$, $7.40$, $7.24$ and $7.14$.  Fitting
Eq.~\eqref{eq:fieldtransform} over the same window returns
$s=7.64$, $7.40$, $7.24$ and $7.13$ and
$m\kappa=0.0706$, $0.1930$, $0.3954$ and $0.7974$.  The transform therefore
accounts for the fitted exponents to the quoted precision, and the excess of $s$ over its asymptotic value $7$, which grows as $\delta$ decreases, is a
finite-window effect (for smaller $\delta$ the window lies nearer the crossover scale $\omega_0\sim1/(4\tau)$, below which the cusp law $\omega_0^{-8}$ still applies) rather than a numerical artefact.  The Sauter pulse is smoother still in this sense:
its nearest poles are at $t=\pm i\pi a/2$, giving a much steeper large-energy
suppression, approximately $e^{-2\pi a\omega_0}$.

The crossover scale also explains why the cusp limit is pointwise but not
uniform in momentum.  For $\omega_0\ll1/(4\tau)$ the exponential factor is
close to unity and a rounded spectrum can be almost indistinguishable from the
cusp.  At $\omega_0\gtrsim1/(4\tau)$ the exponential suppression becomes
visible, however small $\tau$ is.  Thus increasingly large momenta resolve
increasingly fine temporal smoothing.

The ultraviolet tail matters for three reasons.  First, it is a clean
diagnostic of the differentiability and complex-time analytic structure of
the pulse, whereas the central spectral peak is affected strongly by the peak
field and impulse.  Second, it determines how large a momentum cutoff is
needed in numerical integrations.  Third, in the perturbative weak-field
regime the same high-frequency Fourier content that controls the ultraviolet
tail can materially affect the total yield.  For the strong-field parameters
used in the main figures, however, the tail itself contains little particle
number.  The $\omega_0^{-8}$ law applies at fixed $p_\perp$; in a generic
three-dimensional large-momentum direction $\epsilon_\perp^2$ can grow as
$p^2$, so Eq.~\eqref{eq:cusptail} behaves as $N_{\mathbf p}\sim p^{-6}$.
With the phase-space factor $p^2dp$, the remaining density tail therefore
falls as $\int p^{-4}dp$ and is still rapidly convergent.

\subsection{Momentum-integrated pair density}\label{sec:density}

Including both spin states, the asymptotic number density is
\begin{align}
 n^{\rm out}
 &=\frac{2}{(2\pi)^3}\int d^3p\,N_{\mathbf p}^{\rm out}\nonumber\\
 &=\frac{1}{2\pi^2}\int_{-\infty}^{\infty}dp_z
 \int_0^\infty p_\perp\,dp_\perp\,N_{\mathbf p}^{\rm out}.
 \label{eq:totaldensity}
\end{align}
The factor of two accounts for the two spin states.  The integral is dominated
by the region around the spectral maximum; the far ultraviolet tail is
important for convergence tests but contributes only a small fraction of the
total density for the parameters considered here.

\begin{figure}[tbp]
\centering
\includegraphics[width=\textwidth]{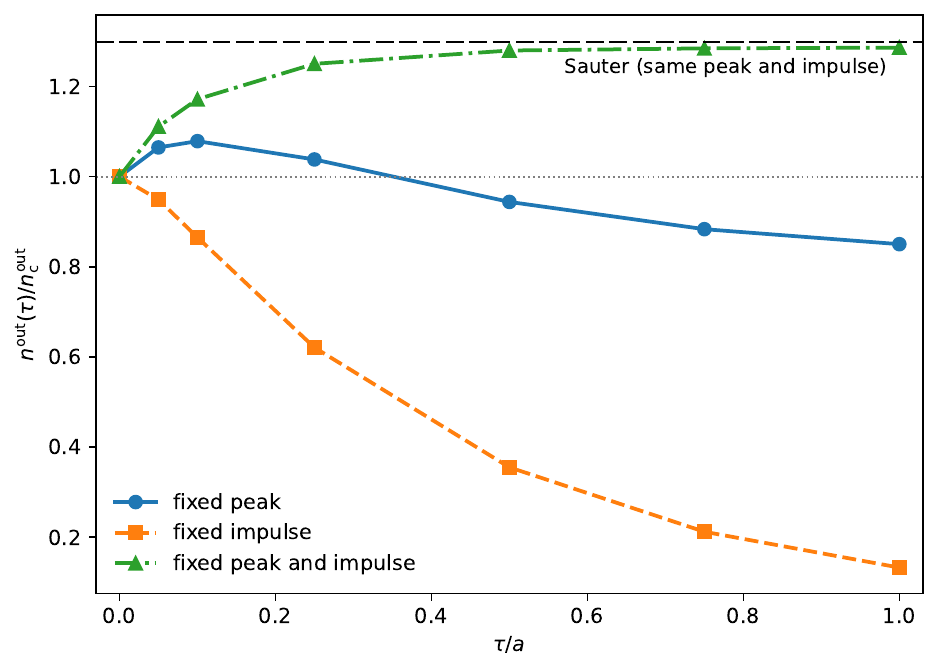}
\caption{Momentum-integrated asymptotic number density, normalised by the
cusp value, as a function of $\delta=\tau/a$ for $ma=1$ and $eE_0/m^2=1$.
The dashed horizontal line marks the Sauter pulse with the same peak and
impulse as the cusp.  It is drawn as a level rather than as a point because
the Sauter profile is not a member of the family and carries no value of
$\tau$; $\delta=0$ is the cusp.  The fixed peak-and-impulse family approaches
this level as the centre is rounded.}
\label{fig:integrateddensity}
\end{figure}

Figure~\ref{fig:integrateddensity} shows the total out density, normalised by
the cusp value, which for the parameters~\eqref{eq:parameters} is
\begin{equation}
 \frac{n^{\rm out}_{\rm c}}{m^3}=1.1149\times10^{-3}.
 \label{eq:cuspnumberdensity}
\end{equation}

\emph{Fixed peak.}  The density rises by $6.4\%$ at $\delta=0.05$ and reaches
a maximum enhancement of $7.7\%$ near $\delta=0.1$.  It then falls to $0.943$
of the cusp value at $\delta=0.5$ and $0.849$ at $\delta=1$.

\emph{Fixed impulse.}  The density decreases monotonically, to $0.864$ at
$\delta=0.1$, $0.354$ at $\delta=0.5$ and $0.132$ at $\delta=1$.  This mainly
reflects the reduction of the peak field.

\emph{Fixed peak and impulse.}  The density increases monotonically with $\delta$:
$1.110$, $1.170$, $1.249$, $1.278$ and $1.285$ times the cusp value at
$\delta=0.05$, $0.1$, $0.25$, $0.5$ and $1$.  It saturates close to the Sauter
value, $1.297$.  With the peak field and the impulse both held fixed, the cusp
therefore produces about $23\%$ fewer pairs than the Sauter pulse of the same
peak and area.  At this field strength the algebraic high-momentum tail of the cusp is too
small to compensate for the lower production around the spectral maximum.
The sign of this comparison is nevertheless field-strength dependent.

\emph{Other parameters.}  Table~\ref{tab:scan} repeats the calculation for
$ma=0.5$ and $2$ at $eE_0/m^2=1$, and for $eE_0/m^2=0.5$ at $ma=1$.  At fixed
impulse the density always decreases monotonically, to between $7\%$ and
$29\%$ of the cusp value at $\tau/a=1$.  At fixed peak and impulse, all
strong-field sets ($eE_0/m^2=1$) show a monotonic enhancement.  At $\tau/a=1$
it ranges from $28\%$ to $70\%$, and the Sauter pulse lies slightly above the
$\tau/a=1$ member.  For $eE_0/m^2=0.5$ the enhancement is non-monotonic: it
reaches $18\%$ at $\tau/a=0.25$ and falls to $2\%$ at $\tau/a=1$, with the
Sauter pulse also only $2\%$ above the cusp.  This value is not a numerical
artefact.  Repeating the calculation with 12 quadrature nodes per panel, a
momentum cutoff of 40 and tolerances tightened by two orders of magnitude
changed the ratios by less than $10^{-3}$.  The field strength $eE_0/m^2=0.5$ lies close to the crossover between the
strong-field enhancement and the perturbative weak-field behaviour.  The
fixed-peak behaviour is also regime dependent.  The shallow maximum
near $\tau/a=0.1$ found for $ma=eE_0/m^2=1$ moves to $\tau/a\approx0.25$ for
$ma=0.5$.  It becomes a monotonic increase (to $1.44$) for $ma=2$ and, after a rise of about $1\%$ at $\tau/a=0.1$, a rapid
decrease (to $0.32$) for $eE_0/m^2=0.5$.  Statements about ``enhancement by
rounding'' at fixed peak are therefore not transferable between regimes.

\begin{table}[tbp]
\centering
\caption{Momentum-integrated out density $n^{\rm out}(\tau)/n^{\rm out}_{\rm c}$
for four parameter sets.  The column $n^{\rm out}_{\rm c}/m^3$ gives the cusp
density, and the last column the Sauter pulse with the same peak and impulse
as the cusp.}
\begin{tabular}{@{}llllccccc@{}}
\toprule
$ma$ & $eE_0/m^2$ & $n^{\rm out}_{\rm c}/m^3$ & family & $\tau/a=0.1$ & $0.25$ & $0.5$ & $1$ & Sauter \\ \midrule
1 & 1 & $1.1149\times10^{-3}$ & fixed peak & 1.077 & 1.037 & 0.943 & 0.849 & \\
 & &  & fixed impulse & 0.864 & 0.620 & 0.354 & 0.132 & \\
 & &  & peak and impulse & 1.170 & 1.249 & 1.278 & 1.285 & 1.297\\[4pt]
0.5 & 1 & $2.0036\times10^{-3}$ & fixed peak & 1.108 & 1.137 & 1.083 & 0.913 & \\
 & &  & fixed impulse & 0.929 & 0.773 & 0.554 & 0.293 & \\
 & &  & peak and impulse & 1.191 & 1.360 & 1.528 & 1.697 & 1.728\\[4pt]
2 & 1 & $7.0364\times10^{-4}$ & fixed peak & 1.117 & 1.164 & 1.251 & 1.439 & \\
 & &  & fixed impulse & 0.807 & 0.531 & 0.282 & 0.100 & \\
 & &  & peak and impulse & 1.152 & 1.211 & 1.261 & 1.317 & 1.330\\[4pt]
1 & 0.5 & $2.2379\times10^{-4}$ & fixed peak & 1.011 & 0.851 & 0.596 & 0.324 & \\
 & &  & fixed impulse & 0.837 & 0.555 & 0.270 & 0.070 & \\
 & &  & peak and impulse & 1.155 & 1.181 & 1.125 & 1.021 & 1.020 \\ \bottomrule
\end{tabular}
\label{tab:scan}
\end{table}

Table~\ref{tab:scan} tests whether the trends found for the reference
parameters persist when the pulse duration and field strength are changed.
The fixed-impulse family is suppressed throughout the scan, while the
fixed-peak family can increase or decrease depending on the regime.  At fixed
peak and impulse, smoothing gives a clear enhancement for the three
$eE_0/m^2=1$ cases, but the enhancement becomes small when the field is reduced
to $eE_0/m^2=0.5$.  The table therefore shows both the robustness of the
fixed-impulse suppression and the need to specify the normalisation and field
regime before attributing an enhancement or suppression to rounding itself.

\emph{Weak-field limit.}  To locate the crossover we followed the fixed
peak-and-impulse family and the Sauter pulse to weaker fields at $ma=1$
(Table~\ref{tab:weak}).  As $eE_0/m^2$ decreases, the ratios converge to their
perturbative limits.  To leading order in $E_0$, and with $eA\ll m$,
Eq.~\eqref{eq:firstorder} gives
$N^{\rm out}_{\mathbf p}\simeq e^2\epsilon_\perp^2|\widetilde E(2\omega)|^2/(4\omega^4)$,
where $\widetilde E(\Omega)=\int E(t)e^{i\Omega t}dt$ and $\omega$ is the free
energy.  Production then depends only on the Fourier spectrum of the pulse at
$\Omega=2\omega\geq2m$.  For the cusp this spectrum is the Lorentzian
$\widetilde E_{\rm c}(\Omega)=2E_0a/(1+\Omega^2a^2)$, which decays
algebraically.  For the smooth pulses it decays exponentially, as
$e^{-\tau\Omega}$ for the rounded family and $e^{-\pi a\Omega/2}$ for the
Sauter pulse.  Mild rounding shortens the tails ($a_s<a$), which raises the
spectrum near threshold and increases the yield.  Strong rounding removes the
high-frequency content above threshold and reduces it.  In the perturbative
limit the Sauter pulse therefore produces $15\%$ fewer pairs than the cusp, and
the $\tau/a=1$ member $14\%$ fewer.  The kinetic results at $eE_0/m^2=0.1$
already lie within about $1\%$ of these limits.  For the strongly rounded
$\tau/a=1$ pulse and for the Sauter pulse, the reversal from weak-field
suppression to enhancement at $eE_0/m^2=1$ is therefore genuinely
non-perturbative.  For milder rounding, by contrast, an enhancement is already
present in the perturbative limit and is strengthened in the strong-field
regime.  Among the values sampled in Table~\ref{tab:weak}, in the fixed peak-and-impulse family rounding through
$\tau/a=0.5$ enhances production at every field strength considered, whereas
the $\tau/a=1$ member changes from enhancement to suppression as the field is
reduced.

\begin{table}[tbp]
\centering
\caption{Momentum-integrated density of the fixed peak-and-impulse family and
of the Sauter pulse, relative to the cusp, for $ma=1$ and decreasing field
strength.  The last row is the leading-order perturbative limit
$E_0\to0$.}
\begin{tabular}{@{}lccccc@{}}
\toprule
$eE_0/m^2$ & $\tau/a=0.1$ & $0.25$ & $0.5$ & $1$ & Sauter \\ \midrule
1 & 1.170 & 1.249 & 1.278 & 1.285 & 1.297\\
0.5 & 1.155 & 1.181 & 1.125 & 1.021 & 1.020\\
0.25 & 1.147 & 1.151 & 1.059 & 0.906 & 0.899\\
0.1 & 1.144 & 1.141 & 1.037 & 0.868 & 0.859\\
$\to0$ (perturbative) & 1.143 & 1.139 & 1.032 & 0.860 & 0.850 \\ \bottomrule
\end{tabular}
\label{tab:weak}
\end{table}

Table~\ref{tab:weak} makes the crossover particularly transparent.  At
$eE_0/m^2=1$ all of the fixed peak-and-impulse pulses shown produce more pairs
than the cusp, whereas at weaker fields the most strongly rounded member and the
Sauter pulse fall below the cusp result.  The approach to the last row confirms
that this reversal is the transition to the perturbative regime, where the
high-frequency Fourier content of the pulse becomes more important than the
time spent close to the peak field.

\subsection{Time-resolved particle number}\label{sec:time}

\begin{figure}[tbp]
\centering
\includegraphics[width=\textwidth]{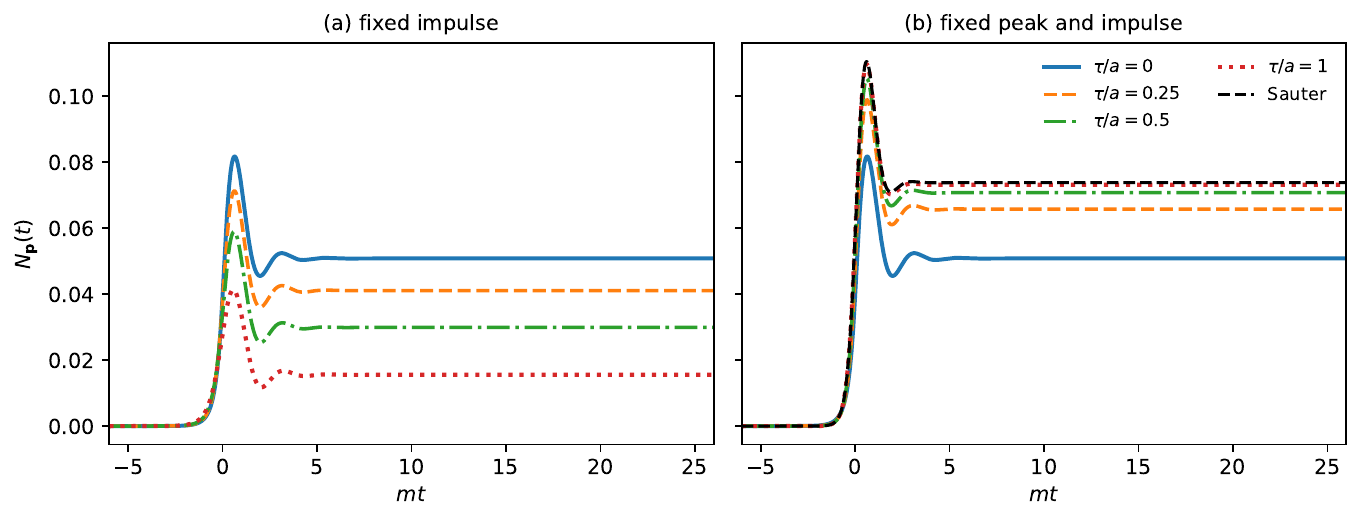}
\caption{Instantaneous particle number for $q_z=1$, $q_\perp=0$, $ma=1$ and
$eE_0/m^2=1$ in (a) the fixed-impulse and (b) the fixed peak-and-impulse
families.  The dashed curve in (b) is the Sauter pulse.  ``Overshoot'' denotes
the temporary rise of $N_{\mathbf p}(t)$ above its final asymptotic value.
Each finite-time value corresponds to the out occupation of an auxiliary
pulse truncated abruptly at that time \protect\cite{Ilderton2022}.}
\label{fig:time}
\end{figure}

Figure~\ref{fig:time} shows $N_{\mathbf p}(t)$ for $q_z=1$ and $q_\perp=0$.
For the fixed-impulse and fixed peak-and-impulse families this mode lies close
to the maximum of the final spectrum, so the comparison is not obscured by a
shift of the spectral centre.

Every curve rises as the field approaches its maximum, reaches a value larger
than its final asymptotic value, and then relaxes through damped oscillations.
We use the word \emph{overshoot} in this literal sense: the instantaneous
quantity $N_{\mathbf p}(t)$ temporarily exceeds
$N_{\mathbf p}^{\rm out}$ before settling to it.  For the parameters shown,
the overshoot occurs near $mt\simeq0.6$ for the cusp, all rounded pulses and
the Sauter pulse.  Its height decreases from about $0.082$ to $0.041$ in the
fixed-impulse family and increases from about $0.082$ to $0.110$ in the fixed
peak-and-impulse family, reaching about $0.111$ for the Sauter pulse.

The kinetic equations explain why this need not be monotonic.  The change of
the occupation is
\begin{equation}
 \dot N_{\mathbf p}=\frac12Q_{\mathbf p}u_{\mathbf p}.
\end{equation}
The coherence variable $u_{\mathbf p}$ is coupled to
$v_{\mathbf p}$ and rotates with the instantaneous frequency $2\omega$.
Consequently $u_{\mathbf p}$ can change sign while the field is still
non-zero.  After the initial rise this coherent phase evolution can make
$\dot N_{\mathbf p}<0$, driving the instantaneous occupation back towards its
final value and producing the subsequent oscillations.  The overshoot is
therefore a coherent interference effect in the instantaneous Bogoliubov
basis, not a statement that a larger number of permanent pairs was physically
present and later annihilated.

There is an additional interpretational point.  At any finite time $t_*$,
$N_{\mathbf p}(t_*)$ equals the out occupation of an auxiliary pulse that is
terminated abruptly at $t_*$.  Moving along a time-resolved curve therefore
compares different truncated backgrounds.  The sudden termination itself has
high-frequency content and can contribute to the oscillatory behaviour.
Because the same overshoot is present for the analytic Sauter pulse and for
every rounded member, it cannot be used as a signature of the cusp.  The
quantity with an unambiguous particle interpretation for the complete pulse is
the asymptotic limit $N_{\mathbf p}^{\rm out}$.

\section{Discussion}\label{sec:discussion}

The rounded family provides a controlled bridge between the exactly solvable
exponential peak field and smooth backgrounds with the same exponential
character at large $|t|$.  Its analytic structure is different from that of
the Sauter pulse: the rounded exponential has branch points at
$t=\pm i\tau$, whereas the Sauter pulse has poles at
$t=\pm i\pi T/2$.  The distance of these singularities from the real axis is
not merely a mathematical detail.  It determines how rapidly the
high-frequency content of the pulse is suppressed and therefore leaves a
direct imprint on the large-momentum pair spectrum.

It is useful to separate the spectrum into two physically different regions.
The first is the neighbourhood of the spectral maximum.  Pair creation is
strongest when the electric field is large and the instantaneous energy gap
is small.  For an even pulse centred at $t=0$, the field is maximal there and
the longitudinal gap is minimised for modes satisfying
\begin{equation}
 P(0)=p_z-eA(0)\simeq0.
\end{equation}
Since $A(0)=\mathcal I/2$, the maximum is expected near
\begin{equation}
 p_z^{\rm max}\simeq\frac{e\mathcal I}{2}.
\end{equation}
This explains the spectral shift in the fixed-peak family without invoking any
new dynamical mechanism: rounding increases the impulse, so the value of
canonical momentum whose kinetic momentum vanishes at the pulse centre moves
to larger $p_z$.  In the fixed-impulse and fixed peak-and-impulse families,
$\mathcal I$ is unchanged and the spectral centre remains essentially fixed.

The height of the central maximum is controlled by a different balance.
Pair production is exponentially sensitive to the field strength in the
non-perturbative regime, and it is also enhanced when a mode spends more time
in the region where the gap is small.  At fixed impulse the peak field falls
as the pulse is rounded, so the central spectrum is strongly suppressed.  At
fixed peak and impulse, by contrast, the maximum field and the potential step
are unchanged.  Rounding replaces the sharp cusp by a broader cap and
shortens the tails; the field therefore remains close to $E_0$ for longer
around $t=0$.  For the strong-field parameters studied here this increases the
central peak and the integrated yield.

The ultraviolet tail probes something else.  At very large momentum the
occupation is small and the production amplitude is governed by rapid phase
oscillations.  The detailed height of the peak field becomes less important
than the differentiability and complex-time singularity structure of the
pulse.  The discontinuity of $\dot E$ in the cusp prevents complete
high-frequency cancellation and produces the algebraic law
\eqref{eq:cusptail}.  Once the cusp is rounded, analyticity in a finite strip
restores an exponential suppression set by $\tau$.  It is therefore possible
for the same rounding operation to \emph{increase} the spectrum near its
maximum while simultaneously \emph{decreasing} the far ultraviolet tail.
There is no contradiction: the two momentum regions test different
properties of the background.

This distinction also clarifies the role of the three normalisations.  The
fixed-peak family keeps the local maximum field unchanged but changes the
total impulse, so both the position of the spectrum and the integrated
production can move for reasons unrelated to the removal of the cusp.  The
fixed-impulse family fixes the in-to-out kinetic-momentum shift but lowers the peak
field, making it useful for isolating the importance of the maximum field
strength.  The fixed peak-and-impulse family holds both of these dominant
scales fixed and is therefore the cleanest of the three for asking whether the
remaining pulse shape matters.  The three families are not competing
definitions of the same comparison; they are complementary controls that
separate peak-strength, impulse and shape effects.

The momentum-integrated density reflects a competition between the central
part of the spectrum and the ultraviolet tail.  In the strong-field regime
the integral is dominated by momenta near the spectral maximum, so the longer
residence near the peak field in the smooth fixed peak-and-impulse pulses
wins.  For $ma=eE_0/m^2=1$ this produces an enhancement of about $28\%$ at
strong rounding, and the Sauter pulse gives a similar result.  In the
perturbative weak-field regime the balance changes.  Pair production then
samples the Fourier transform of the pulse at frequencies above the
two-particle threshold.  The cusp has an algebraically decaying Fourier
spectrum, while the smooth pulses are exponentially suppressed; for
sufficiently strong rounding, and for the Sauter pulse, the cusp consequently
produces the larger total yield.  The same non-analyticity that generates
the ultraviolet tail therefore also explains the weak-field advantage of the
cusp.

The finite-time structures have a different status.  The overshoot and
oscillations arise from coherent evolution of the Bogoliubov amplitudes and
from the interpretation of the instantaneous particle number as the out
number of an abruptly truncated auxiliary pulse.  Their presence for the
Sauter pulse and for every rounded member shows that they do not diagnose the
cusp.  The robust cusp-sensitive quantity is instead the asymptotic
large-momentum behaviour.

The rounded family may also be useful in semiclassical analyses.  The complex
turning points satisfy
\begin{equation}
 p_z-eA_\tau(t)=\pm i\epsilon_\perp,
\end{equation}
while the background itself has branch points at $\pm i\tau$.
The integrand of the first-order amplitude, Eq.~\eqref{eq:firstorder}, therefore has two kinds of complex-time singularities.  The turning points are the zeros of $\omega$, where $Q_{\mathbf p}$ has poles and the phase $\theta_{\mathbf p}$ has branch points.  They depend on $\mathbf p$ and on the whole potential $A_\tau$, and in the semiclassical treatments of Refs.~\refcite{DumluDunne2011,DumluDunne2010} they set the exponent of pair production.  The singularities of the field itself, here $\pm i\tau$, are the second kind.  We concentrated on the latter in the ultraviolet analysis because they are what distinguishes the cusp from the rounded pulses.  The turning-point equation involves $E$ only through $A_\tau$, and $A_\tau\to A_{\rm c}$ uniformly on the real axis as $\tau\to0$.  The algebraic tail \eqref{eq:cusptail}, in contrast, is generated by the jump of $\dot E$ at $t=0$, a singularity of the field itself, and the factor $e^{-4\tau\omega_0}$ is the contribution of the branch points.  This identification is supported by the fitted decay rates of Sec.~\ref{sec:uv}, which reproduce $4\tau$ over the window studied.  It is not claimed to hold for all parameters: whichever family of singularities gives the weaker exponential suppression controls the leading behaviour, and for broad rounding, or for momenta where the turning points lie closer to the real axis than $\pm i\tau$, the turning points can be expected to compete.  Singularities of this kind also control the interference structure of the spectrum\cite{AkkermansDunne2012}.
Tracking how the turning points and their Stokes lines reorganise as $\tau\to0$
\cite{DumluDunne2011,DumluDunne2010} would provide a complementary
semiclassical description of how the smooth problem approaches the exact cusp.

Several limitations remain.  The mode-resolved calculations emphasise the
representative regime $ma=eE_0/m^2=1$, while the density scan shows that the
quantitative effect of rounding depends on both pulse duration and field
strength.  The crossover between enhancement and suppression at fixed peak
and impulse has been mapped in detail only for $ma=1$.  In addition, the
cusp-tail formula \eqref{eq:cusptail} gives only the leading high-energy term,
and the smooth-pulse analysis identifies the leading exponential
$e^{-4\tau\omega_0}$ without deriving the complete algebraic prefactor.
Determining that prefactor and relating it directly to the branch-point
structure would sharpen the asymptotic comparison.

\section{Conclusions}\label{sec:conclusion}

We have studied Dirac pair production in a smooth family of electric pulses
that converges to the exactly solvable exponential peak field with a cusp at
its maximum.  The family keeps the exponential tails and replaces the cusp by
a rounded cap whose width $\tau$ sets the distance of the complex branch points
$\pm i\tau$ from the real axis.  The fermionic quantum-kinetic equations
reproduce the exact cusp spectrum to better than $2\times10^{-9}$ relative accuracy.

The cusp-specific, basis-independent signature is the ultraviolet tail of the
out spectrum.  For the cusp it is algebraic,
$N^{\rm out}\simeq(eE_0\epsilon_\perp)^2/(16a^2\omega_0^8)$, and rounding
replaces it by $\omega_0^{-7}e^{-4\tau\omega_0}$: a different algebraic power
together with exponential suppression set by the branch points at $\pm i\tau$.
Near the spectral maximum the effect of
rounding depends on the normalisation.  At fixed peak, the density changes by
at most $+7.7\%$ and $-15.1\%$ for $0<\tau/a\leq1$, mainly through the growing
impulse.  At fixed impulse, it falls to $13.2\%$ of the cusp value because the
peak field is lowered.  At fixed peak and impulse, rounding increases the
density by up to $28.5\%$, approaching the Sauter pulse of the same peak and
area.  These percentages refer to $ma=eE_0/m^2=1$.  Across the parameters
scanned, the fixed-impulse suppression persists and the fixed-peak trend
changes sign.  For strongly rounded pulses, the strong-field enhancement involves a
non-perturbative reversal: in the weak-field limit the $\tau/a=1$ member
produces about $14\%$ fewer pairs than the cusp and the Sauter pulse about
$15\%$ fewer.  At fixed peak and impulse, mild and moderate rounding can already enhance the yield in
the perturbative limit, although the enhancement is larger at strong field.  The transient overshoot of the instantaneous particle number appears
for every pulse considered, including the Sauter pulse.  Interpreted as the
out spectrum of an abruptly truncated field, it does not probe the cusp.

\section*{Data availability}

The data that support the findings of this article were generated by direct integration of Eqs.~\eqref{eq:gauge} and
\eqref{eq:qke} and by evaluation of Eq.~\eqref{eq:exactN}.  The numerical data underlying Figs.~\ref{fig:finite-momentum}--\ref{fig:time} and the parameter scans of Tables~\ref{tab:scan} and~\ref{tab:weak}, and the Python scripts used to generate Figs.~\ref{fig:fields}--\ref{fig:time}, are included as supplementary material with the journal version of this article; further code is available from the author on reasonable request.

\end{document}